\documentclass[aps,prd,twocolumn,showpacs,superscriptaddress,nofootinbib,preprintnumbers]{revtex4-2}

\usepackage[pdftex,colorlinks]{hyperref}
\usepackage[dvipsnames]{xcolor}
\definecolor{phthaloblue}{rgb}{0.0, 0.06, 0.54}

\hypersetup{
    colorlinks=true,
    linkcolor=NavyBlue,
    citecolor=NavyBlue,
    filecolor=NavyBlue,
    urlcolor=NavyBlue,
    }
\usepackage[pdftex]{graphicx}
\usepackage{bm}
\usepackage{cancel}
\usepackage{here}
\usepackage{comment,braket}
\usepackage{epsf}
\usepackage{amsmath}
\usepackage{graphics}
\usepackage{amsfonts}
\usepackage{amssymb}
\usepackage{latexsym}
\usepackage{color}
\usepackage{natbib}
\usepackage{slashed}
\usepackage[normalem]{ulem}
\usepackage{booktabs}
\usepackage{multirow}
\input{colordvi.tex}
\usepackage{feynmp}
\usepackage[utf8]{inputenc}
\DeclareUnicodeCharacter{2212}{-}
\usepackage{orcidlink}
\definecolor{wildstrawberry}{rgb}{1.0, 0.26, 0.64}

\begin{document}

\preprint{\tt FERMILAB-PUB-26-0847-T}
\preprint{\tt YITP-26-180}

\title{Searching for a Higgs-mixed Scalar at $\mu$TRISTAN}

\author{Patrick J.~Fox\,\orcidlink{0000-0001-5906-2204}}
\email{pjfox@fnal.gov}
\affiliation{Theory Division, Fermi National Accelerator Laboratory, Batavia, IL 60510, USA}
\author{Ryuichiro Kitano\,\orcidlink{0000-0002-9974-8099}}
\email{ryuichiro.kitano@yukawa.kyoto-u.ac.jp}
\affiliation{Yukawa Institute for Theoretical Physics, Kyoto University, Kyoto 606-8502 Japan}
\author{Isaac R.~Wang\,\orcidlink{0000-0003-0789-218X}}
\email{isaacw@fnal.gov}
\affiliation{Theory Division, Fermi National Accelerator Laboratory, Batavia, IL 60510, USA}

\begin{abstract}
  A scalar singlet that mixes with the Higgs bosons provides a well-motivated extension of the Standard Model Higgs sector and a portal to new physics. 
  For scalar masses in the $12-100$ GeV range, the strongest constraints come from LEP searches.
  We show that the proposed $\mu$TRISTAN collider experiment is sensitive to a mixing angle between $0.02$ and $0.15$ over this mass range with an integrated luminosity of $1~\rm ab^{-1}$.
Using the ALP-Higgs model as an example, we demonstrate that this sensitivity can probe a significant portion of the parameter space where the electroweak phase transition can be strongly first-order.
\end{abstract}

\bigskip
\maketitle

\section{Introduction}
The discovery of the Higgs boson marked a major milestone for the success of the Standard Model (SM) of particle physics, while leaving multiple fundamental questions unanswered.
First, the properties of the Higgs boson are far from being fully understood.
On the one hand, its couplings to some of the SM particles are currently measured with uncertainty at the few-percent level~\cite{ATLAS:2022vkf,CMS:2022dwd,ATLAS:2025qxq,CMS:2026nce}.
On the other hand, ample possibilities remain for the Higgs boson to couple to particles beyond the Standard Model (BSM).
For example, the exotic branching ratio of the Higgs is only constrained to be less than $10^{-2}$~\cite{ATLAS:2025qyn}, allowing the Higgs to couple to light BSM particles.
Second, gaps between SM predictions and the observed universe point towards BSM physics, including the origin of matter-antimatter asymmetry and the particle nature of dark matter.

A well-known extension to the SM introduces an additional scalar that couples to the Higgs boson while being a singlet under the SM gauge group.
In general, if the scalar field acquires a non-zero vacuum expectation value (vev), it can mix with the Higgs and couple to all particles that the Higgs couples to, with the coupling strength universally rescaled by the mixing angle.
This scalar particle can render the electroweak phase transition to be strong first-order, providing the out-of-equilibrium condition for baryogenesis~\cite{Pietroni:1992in,Choi:1993cv,Ham:2004cf,Noble:2007kk,Ahriche:2007jp,Profumo:2007wc,Barger:2007im,Barger2008,Das:2009ue,Ashoorioon:2009nf,Barger:2011vm,Espinosa:2011ax,Chung:2012vg,Patel:2012pi,Huang:2014ifa,Curtin:2014jma,Jiang:2015cwa,Kotwal:2016tex,Tenkanen:2016idg,Chen:2017qcz,Chiang:2017nmu,Kurup:2017dzf,Carena:2019une,Friedlander:2020tnq,Azatov:2022tii,Harigaya:2023bmp,Jeong:2018jqe,Jeong:2018ucz}.
It can also mediate the interaction between a dark sector and the SM, fixing the dark matter relic abundance~\cite{Krnjaic:2015mbs}.

Such a scalar singlet has been extensively searched for over a wide range of scalar masses $m_S$. 
For $m_S$ between about 0.1 and 4 GeV, searches for the rare decay $B \to K S^*(\mu\mu)$ at LHCb constrain the mixing angle to $\sin\theta \lesssim 10^{-3}$~\cite{LHCb:2015nkv,LHCb:2016awg} with $S$ being the scalar.
For masses below 100 MeV, the scalar can mediate the rare decay $K \to \pi S$, with searches at CHARM, NA62, and E949 constraining $\sin\theta \lesssim 10^{-4}$~\cite{NA62:2021zjw,NA62:2020pwi,E949:2004uaj,BNL-E949:2009dza,CHARM:1985anb,Winkler:2018qyg}.
The scalar can also be produced in supernovae and modify their cooling.
A recent study excludes scalars with masses below 300 MeV and mixing angles between $10^{-6}$ and $10^{-3}$~\cite{Joseph:2026nut}.
For masses below a few MeV, the long-lived scalar can contribute to the effective number of neutrino species during Big Bang nucleosynthesis and at the formation of the cosmic microwave background, leading to stringent constraints~\cite{Ibe:2021fed,Krnjaic:2015mbs}.
For further details and recent updates, see Refs.~\cite{Krnjaic:2015mbs,Beacham:2019nyx,PBC:2025sny}.
On the contrary, for masses above a few GeV, the scalar can only be produced at colliders.
LEP searches for $ZS$ production over the scalar mass range of 1 to 100 GeV set an upper bound on the mixing angle of $\mathcal{O}(0.1)$~\cite{L3:1996ome,OPAL:2002ifx,LEPWorkingGroupforHiggsbosonsearches:2003ing}.

While experimental searches have been making progress in the past decade, a scalar with mass above 5 GeV but below 100 GeV is particularly difficult to probe.
On the one hand, these scalars are too heavy for beam-dump or cosmological sources to produce.
On the other hand, copious amounts of these scalars might be produced at the LHC, but the QCD backgrounds at masses below $\sim 200~\rm GeV$ dominate over the signal.
Consequently, the current most stringent bound in the mass range between 5 GeV and 100 GeV still comes from the LEP results from 20-30 years ago.
Furthermore, the measurement of Higgs exotic decay $h \to S S$ depends on the details of the Lagrangian rather than the mixing angle itself.

In this work, we consider an $e^- \mu^+$ collider at $\sqrt s = 346$~GeV, dubbed $\mu$TRISTAN, as a possible future experiment 
and study its reach for this singlet scalar particle.
The proposed $\mu$TRISTAN setup consists of a 30 GeV electron beam and a 1 TeV muon beam, 
and it serves as the candidate for the next Higgs factory experiment through the $W^+ W^-$ fusion process.
As the physics potential will be quite different from $e^+ e^-$ based future or past programs, LEP, FCC-ee or ILC, 
we study in detail the future sensitivity to the singlet scalar particle by performing detector simulations as well as
the background estimations. 
We show that the mass region of 12--100~GeV can be newly probed by this experiment. 

This paper is organized as follows.
In Sec.~\ref{sec:muTRISTAN}, we review the proposed $\mu$TRISTAN facility.
In Sec.~\ref{sec:pheno}, we introduce how the scalar can be produced and detected in $\mu$TRISTAN.
In Sec.~\ref{sec:analysis}, we design our search strategy and show the projected sensitivity.
We conclude this work in Sec.~\ref{sec:conclusion}.

\section{$\mu$TRISTAN Overview}
\label{sec:muTRISTAN}

$\mu$TRISTAN considers $e^- \mu^+$ and $\mu^+ \mu^+$ collisions with a relatively small size for the muon storage ring, such as a circumference of $3~\rm km$.
Such a setup is realistic if the ultra-slow $\mu^+$ production technique, followed by the muon acceleration technology, developed at the muon g-2/EDM experiment at J-PARC can be scaled up to the collider-experiment level.
As a minimal design for the $\mu$TRISTAN program, we consider a 3~km collider ring,  comparable in size to the former TRISTAN ring, which operated with 30~GeV $e^+$ and $e^-$ beams
in the 1980s.
Assuming 10~T dipole magnets, comparable to those used at the LHC, 
a ring of this size could accommodate 1~TeV muon beams.
\begin{figure}[t!]
    \centering
    \includegraphics[width=1.0\linewidth]{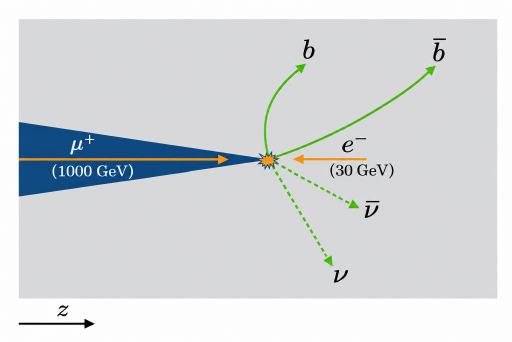}
    \caption{Schematic of the detector and beam setup, along with our choice of axis orientation.  The detector is shown in gray and the tungsten nozzle necessary to shield the detector from beam-induced background is shown in blue.}
    \label{fig:detector}
\end{figure}

Fig.~\ref{fig:detector} shows a schematic of the detector and beam setup.
The center-of-mass energy for this option is $\sqrt{s}=346$~GeV, which is sufficiently high for
copious Higgs boson production through the $W^+W^-$ fusion process.
Because of the asymmetric beam energies, particles produced at the collision point are preferentially boosted
in the direction of the $\mu^+$ beam. Good detector coverage in the forward region is therefore important,
as in the detector concept adopted by the LHCb experiment.
The muon beam pipe needs to be surrounded by a nozzle to suppress beam-induced backgrounds
arising from muon decays in the $\mu^+$ beam. The nozzle is expected to reduce the detector acceptance
within about $10^\circ$ around the incoming muon-beam direction. Since this direction is opposite to that
in which most of the produced particles are boosted, the resulting loss of detector acceptance is not expected
to have a significant impact.  

In order to realize an $e^-\mu^+$ collider at $\sqrt{s}=346$~GeV with an integrated luminosity of $\mathcal{O}({\rm ab}^{-1})$,
ultra-slow muons need to be produced at a rate of $10^{13\text{--}14}$/s and rapidly accelerated to 1~TeV before injection into the 3~km collider ring.
The acceleration scheme requires a dedicated accelerator design to minimize muon losses due to decay.
These requirements pose significant technical challenges and will require substantial R\&D.
Nevertheless, no fundamentally new technology appears to be required, making the realization of such a collider in the foreseeable future a plausible goal.

\section{Phenomenology of Higgs-mixing Singlet Scalar at $\mu$TRISTAN}
\label{sec:pheno}

In this section, we discuss how the singlet scalar can be produced and detected at the $\mu$TRISTAN collider.  
We use \texttt{MadGraph3.6.7}~\cite{Alwall:2011uj,Alwall:2014hca,Frixione:2021zdp,Mattelaer:2021xdr} to generate the collision events and then run \texttt{Pythia8.317}~\cite{Bierlich:2022pfr} to simulate the decay and showering. Detector response of final state particles are simulated by \texttt{Delphes3.5.3}~\cite{deFavereau:2013fsa}. Cross checks were carried out using  \texttt{HEPTAPOD} \cite{Menzo:2025cim}.  
We define $+z$ direction to be along the momentum of the muon beam, see Fig.~\ref{fig:detector}.

\begin{figure*}[t!]
    \centering
    \includegraphics[width=0.98\linewidth]{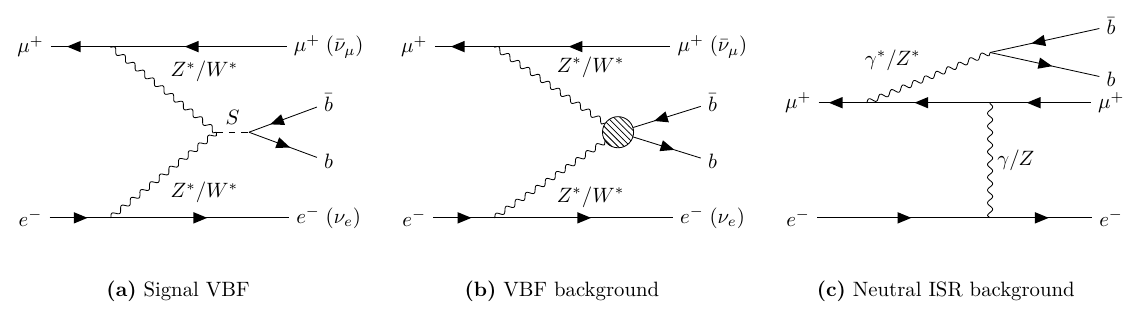}
    \caption{Dominant processes for signal and background events.}
    \label{fig:diagram}
\end{figure*}

\begin{figure}[h]
    \centering
    \includegraphics[width=0.9\linewidth]{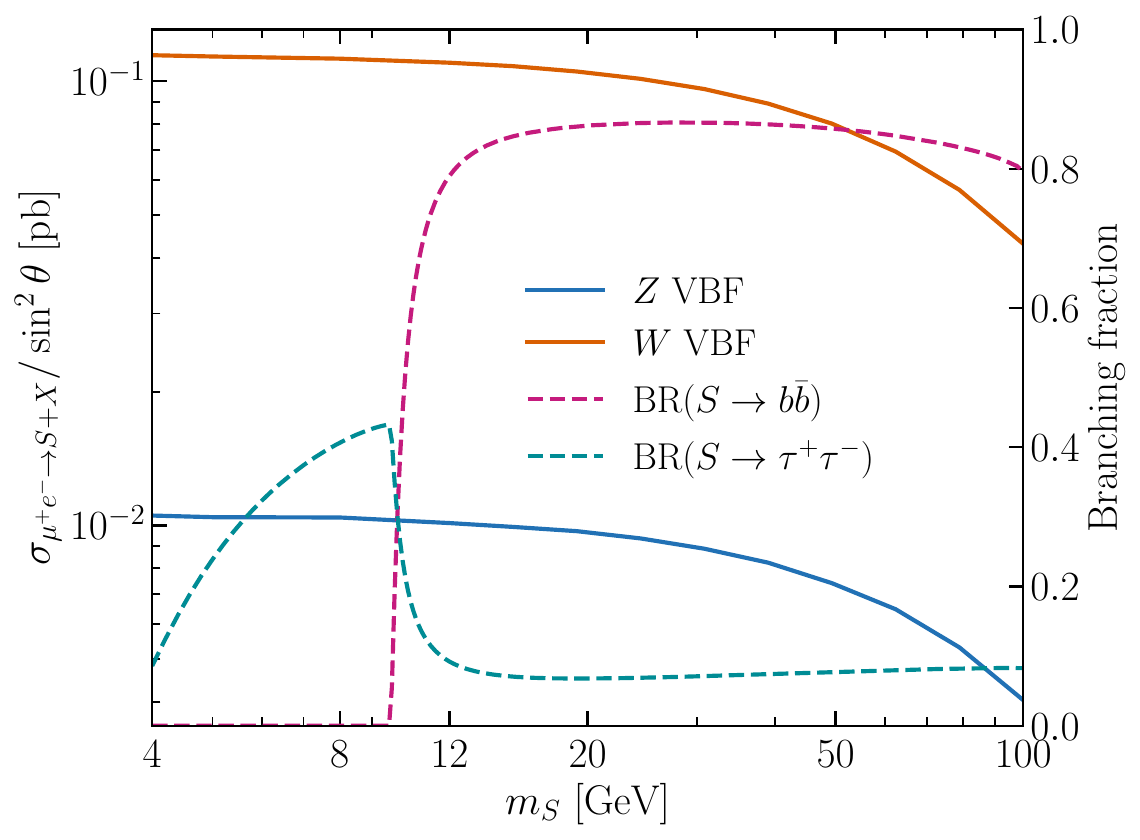}
    \caption{Production cross section for the signal process together with the decay branching ratios of $S\to \bar{b}b$ and $S \to \bar{\tau}\tau$, as a function of the scalar mass.
    }
    \label{fig:signal xsec}
\end{figure}

\subsection{Production of the signal process}

Fig.~\ref{fig:diagram} (a) shows the process of $S$ production.
At the $\mu^+ e^-$ collider, $S$ can be produced via vector boson fusion (VBF) resonantly, including neutral boson VBF mediated by the $Z$ boson and charged boson VBF mediated by the $W$ boson.  We ignore the loop-suppressed process where the singlet is produced through the mixing-induced $\gamma-\gamma-S$ coupling.
Since the scalar $S$ couples to all SM gauge bosons and fermions via mixing with the Higgs, the production cross section behaves as
\begin{align}
    \sigma(\mu^+ e^- \to S + X) = \sigma(\mu^+ e^- \to h + X) \sin^2\theta  \,,
\end{align}
where the Higgs and singlet mass are taken as degenerate, $m_h=m_S$.
Fig.~\ref{fig:signal xsec} shows the production cross section of neutral and charged current VBF for the signal process, as well as the branching ratios for $S \to \bar{b}b$ and $S \to \bar{\tau}\tau$ decays.
The charged VBF has a cross section of about 0.05-0.1 pb for the range of masses we considered in this work, while the neutral VBF production is smaller by a factor of 10.
Therefore, the signal production is dominated by the $W$-boson VBF contribution, whose associated decay products are neutrinos.
The decay branching ratio is computed by running \texttt{HDECAY}~\cite{Djouadi:1997yw}, and is almost constant for scalars heavier than 20 GeV.

\begin{figure}[t!]
    \centering
    \includegraphics[width=\linewidth]{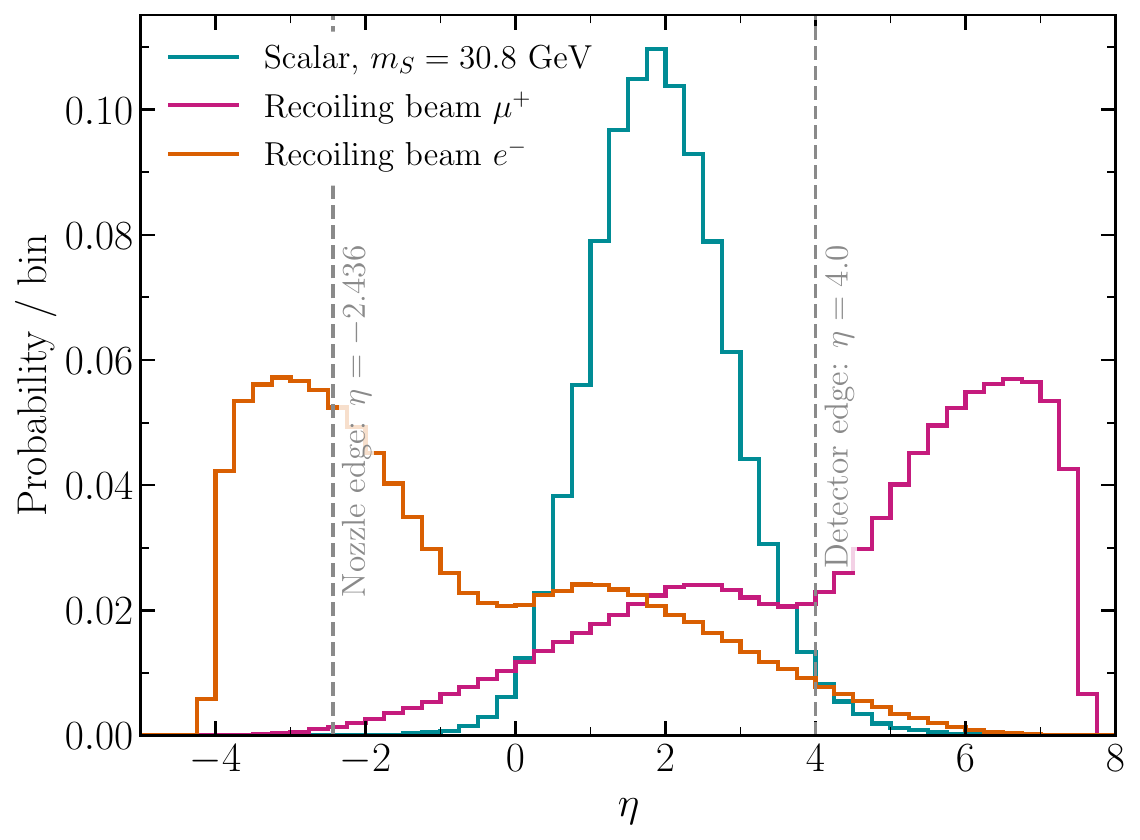}
    \caption{The distribution of pseudo-rapidity of the produced scalar in the signal process (with $m_S = 30.8$ GeV) and recoiled muon/electron in neutral VBF background process. Vertical dashed lines label the detectable region: region between the two vertical lines can be detected.}
    \label{fig:eta}
\end{figure}

Fig.~\ref{fig:eta} shows the distribution of pseudo-rapidity of the produced scalar $S$, for a scalar of mass $m_S = 30.8~\rm GeV$, in the green curve.
Since the collider is highly asymmetric, about $95\%$ of the produced scalars $S$ move towards the $+z$ direction.
The detectable region lies between the two gray vertical dashed lines.
Particles with $\eta < -2.436$ hit the nozzle, while those with $\eta > 4$ move too forward, where no tracking station is placed, and thus full particle identification is not possible.

\begin{figure*}[t!]
    \centering
    \includegraphics[width=0.4\linewidth]{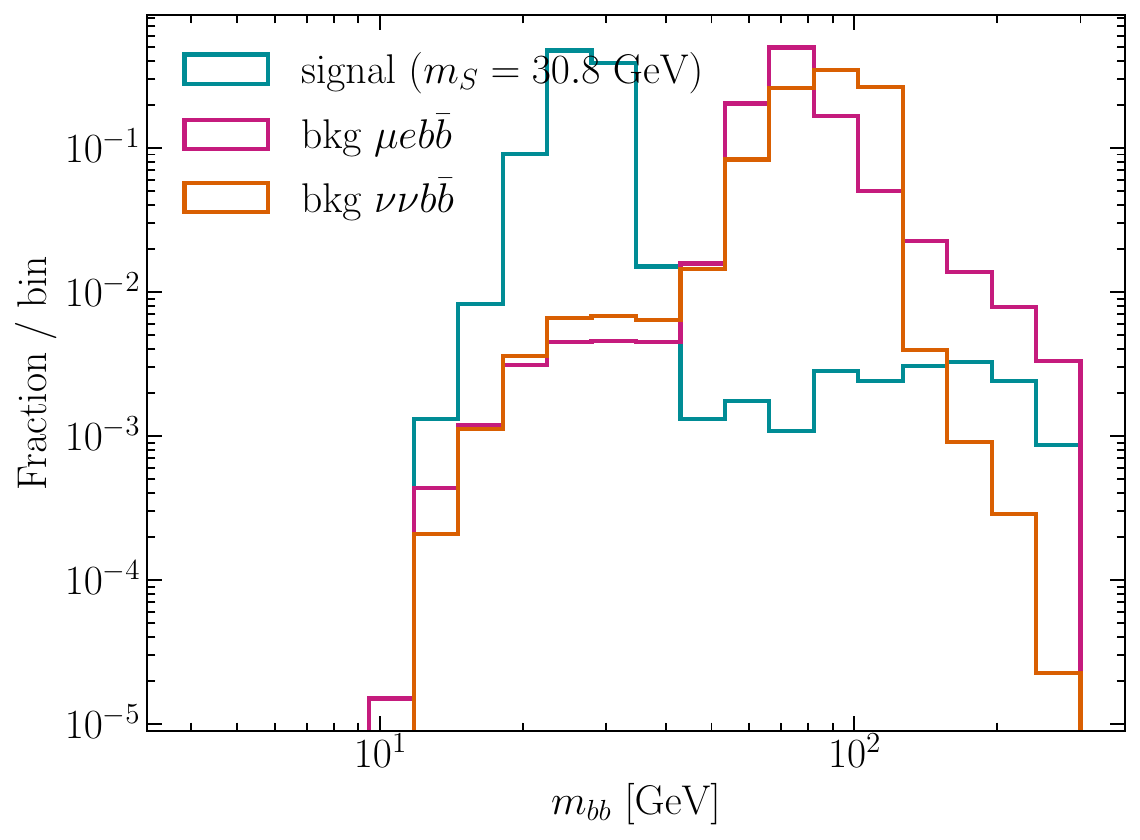}
    \includegraphics[width=0.4\linewidth]{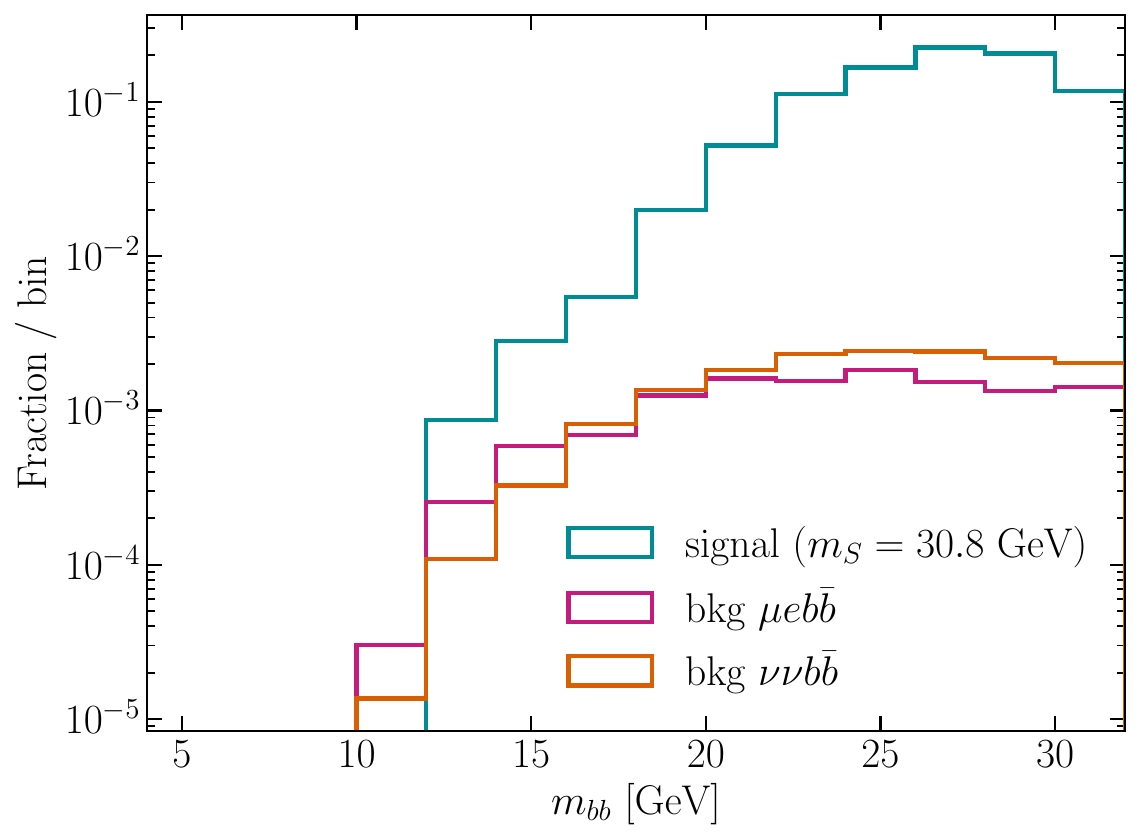}
    \caption{Reconstructed invariant mass $m_{bb}$ distribution at the detector level for $m_S = 30.8~\rm GeV$. The y-axis is normalized by the number of events in the whole sample that has successfully reconstructed at least 2 b-jets. Left: plotted in the mass range of 4-300 GeV with log scale on the x-axis. Right: zoomed-in range 4-32 GeV with linear scale on the x-axis.
    }
    \label{fig:mbb}
\end{figure*}

\subsection{Background production}

Fig.~\ref{fig:diagram} (b) and (c) display examples of the processes for background production in the middle and right panel.
A pair of $b$-jets can be produced via neutral or charged VBF processes similar to the signal process, or it can be produced from neutral initial/final state radiation off the muon or the electron.
The latter process can interfere with the neutral VBF channel, producing a final state with $\mu e \bar{b}b$.

We add the following pre-selection cut for the background to converge, specifically for the soft radiation process
\begin{align}
    \label{eq:precut}
    p_{T, b} > 2.5~\mathrm{GeV}, 
    ~~p_{T,\ell} > 1~\rm GeV\,.
\end{align}
We find that the background of $\mu e \bar{b}b$ final state has a cross section of $\sigma(\mu^+ e^- \to \mu^+ e^- \bar{b}b) = 0.19~\rm pb$, while the charged VBF process has a cross section of $\sigma(\mu^+ e^- \to \bar{\nu}_\mu \nu_e \bar{b}b) = 0.044~\rm pb$.  
Though the former production channel has a larger background, we will show in the later sections that it is dominated by soft processes and can be easily rejected by analysis cuts.

Fig.~\ref{fig:eta} also shows the $\eta$ distribution for the recoiled $\mu^+$ and $e^-$ for the $\mu e \bar{b}b$ background process.
Unlike the produced signal $S$, most of the electrons are still moving towards the $-z$ direction and hit on the nozzle.
Most of the muons are going forwardly with $\eta > 4$ and also misses the detector.
The remaining events, whose muon or electrons might be detected, could be vetoed to help reject backgrounds without losing many signal events, since the signal are dominantly produced via charged VBF.

\subsection{Detector response and sample distributions}
\begin{figure}[t]
    \centering
    \includegraphics[width=1.0\linewidth]{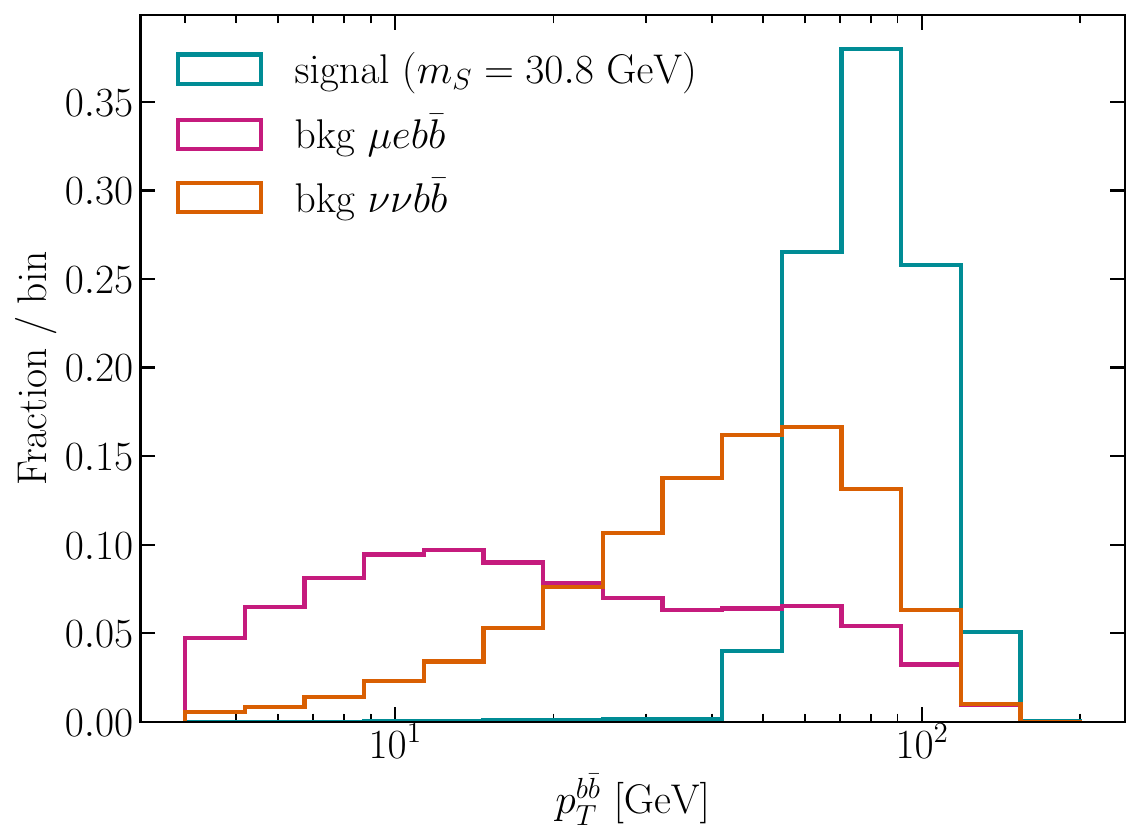}
    \caption{Distribution of the reconstructed total transverse momentum of the $b$-jet pair, $p_T^{bb}$. The y-axis is normalized by the number of events in the whole sample that have successfully reconstructed at least 2 b-jets.}
    \label{fig:ptbb}
\end{figure}
To simulate the detector response of $\mu$TRISTAN, we adapt the \verb|Delphes| HL-LHC card to the assumed $\mu$TRISTAN detector configuration.
A nozzle pre-filter rejects all particles within a cone of half-opening angle $10^\circ$ around the backward beam direction, see Fig.~\ref{fig:detector}.
Assuming ATLAS-like calorimeter performance for $\mu$TRISTAN, we adopt the ECAL energy-resolution parametrization from the ATLAS card for $|\eta|<4.9$ and its HCAL parametrization for $|\eta|<3.2$, improving the resolution relative to the original HL-LHC card.
For the HCAL region $3.2<|\eta|<4.9$, we retain the HL-LHC parametrization, which already matches the ATLAS card.
We also retain the HL-LHC tracking geometry and acceptance, covering $|\eta|<4.0$, to model the expected forward-tracking coverage of $\mu$TRISTAN.

\begin{figure*}[t]
    \centering
    \includegraphics[width=0.9\linewidth]{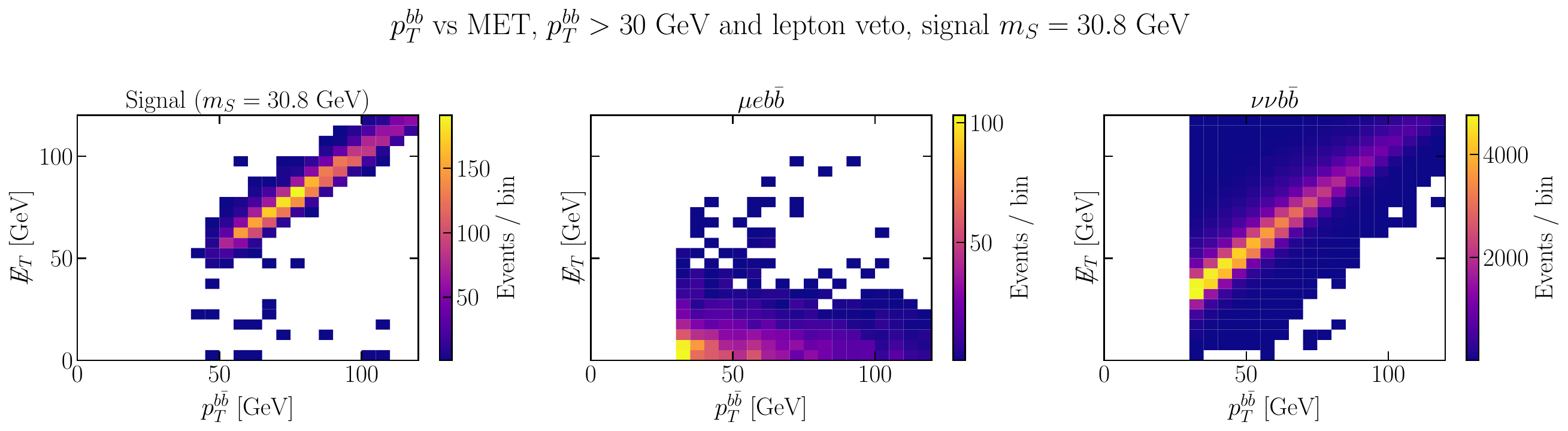}
    \caption{Distribution of $p_T^{bb}$ and MET after requiring $p_T^{bb} > 30~\rm GeV$ and vetoing observed isolated charged lepton. We use the sample with $m_S = 30.8~\rm GeV$. The color bar shows the number of events per bin. The sample sizes for the signal and backgrounds are $10^5$ and $10^6$, respectively.}
    \label{fig:pTbb-MET}
\end{figure*}

One specific choice to be made is the minimal threshold of jet $p_T$ for jet reconstruction.
At the LHC, the detectors are typically only sensitive to jets with $p_T > 25~\rm GeV$.
However, given the advance in detector technologies it might be possible to reconstruct jets of lower $p_T$ at $\mu$TRISTAN.
We evaluate this uncertainty by including different $p_T$ thresholds in the \verb|Delphes| card file and store them separately. 
We found it would be slightly beneficial in the reach to be able to go lower in jet threshold but in the benchmark plots throughout this paper, we use $p_T > 25~\rm GeV$ as the threshold to successfully reconstruct a jet.
After successful jet reconstruction, $b$-tagging efficiency will be applied with the default HL-LHC setup.

Fig.~\ref{fig:mbb} shows the distribution of reconstructed invariant mass of the $bb$ system with $m_S = 30.8~\rm GeV$.
To successfully reconstruct the invariant mass, we pick out the events with at least two identified $b$-jets, and use the two leading jets if there are more than two.  The
$y$-axis is the fraction of total number of these selected events, thus these plots show the shape of the distributions not their relative rates.
In the left panel, we show the distribution of $m_{bb}$ from 4 GeV to 120 GeV in log scale.
One can see that the background events have resonance peaks around 80 GeV, corresponding to Higgs and $Z$ boson resonance.  The resonance masses are reconstructed lower than the particle masses due a combination of neutrinos being in some decays and detector inefficiencies. 
The signal events, in contrast, has a resonance peak close to the scalar mass $m_S$.
These resonance peaks are spread by showering and energy smearing, and thus overlaps are not negligible.
In the right panel, we show the $m_{bb}$ distribution around the scalar resonance peak, $4\,\mathrm{GeV}<m_{bb}<32\,\mathrm{GeV}$.
From the plot, one can see that the probability for the signal events to fall into this range is just 1 order of magnitude higher than for the background events.
Since the production cross section of the signal events at $\sin\theta = 1$ is similar to that of the charged VBF background and 10 times smaller than the $\mu e \bar{b} b$ background, more selection cuts are needed to distinguish signal events from backgrounds.

\begin{table*}[th]
    \centering
    \begin{tabular*}{\textwidth}{@{\extracolsep{\fill}}cccc@{}}
        \toprule
        \multirow{2}{4cm}[-1ex]{\centering Cumulative selection}
        & \multicolumn{3}{c}{Selection efficiency} \\
        \cmidrule(lr){2-4}
        & Signal
        & $\nu\nu b\bar b$
        & $\mu e b\bar b$ \\
        \midrule
        At least two $b$-tagged jets
        & $4.59\%$ & $22.03\%$ & $6.64\%$ \\
        \midrule
        $p_T^{bb}>30~\mathrm{GeV}$
        & $4.57\%$ & $15.50\%$ & $2.04\%$ \\
        \midrule
        Charged-lepton veto
        & $4.10\%$ & $15.43\%$ & $0.23\%$ \\
        \midrule
        $\not\!\!E_T>50~\mathrm{GeV}$
        & $4.07\%$ & $10.76\%$ & $0.0032\%$ \\
        \midrule
        Exactly two reconstructed jets
        & $4.07\%$ & $10.39\%$ & $0.0022\%$ \\
        \bottomrule
    \end{tabular*}
    \caption{Cumulative cut-flow efficiencies for the resolved jet analysis, for 
    $m_S=30.8~\mathrm{GeV}$ signal and the background events.}
    \label{tab:cutflow-efficiency-m30}
\end{table*}

Fig.~\ref{fig:ptbb} shows the distribution of reconstructed total transverse momentum of the $b$-jet pair, $p_T^{bb}$, again normalized by the total number of events with at least 2 $b$-jets.
One can see that the signal event, as well as the charged VBF background events, are peaked around few tens of GeV, while the $\mu e \bar{b}b$ background events peaks around 10 GeV.
This further suggests a selection cuts to require a minimum $p_T^{bb}$ so that we can reduce the background events from $\mu e \bar{b} b$ contribution.

\begin{figure*}[t!]
    \centering
    \includegraphics[width=0.48\linewidth]{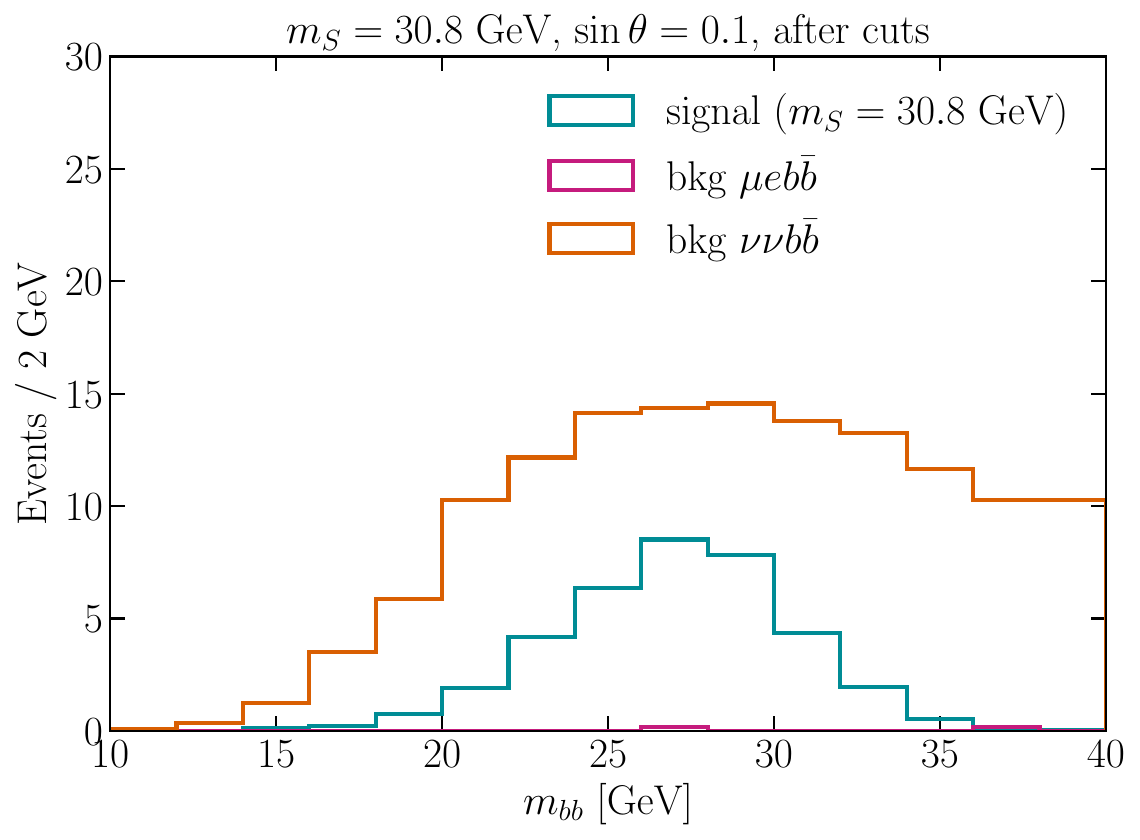}
    \includegraphics[width=0.48\linewidth]{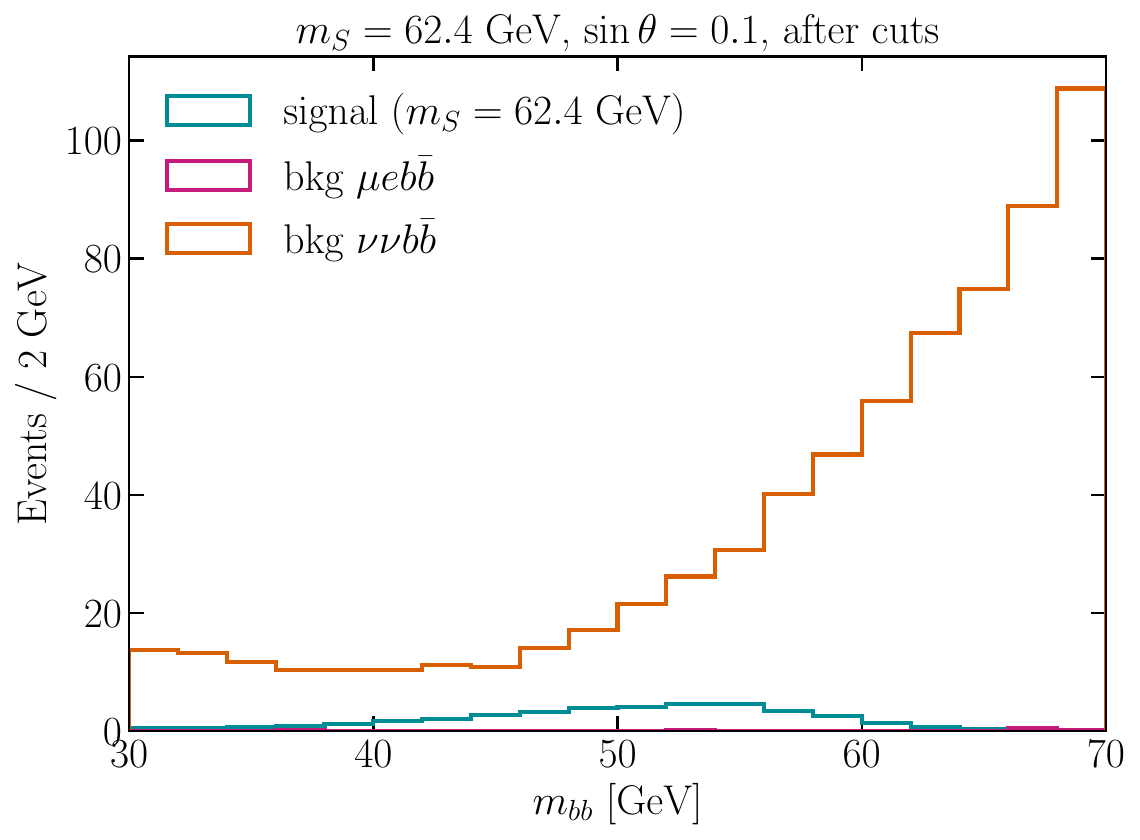}
    \caption{Invariant mass distribution after all the selection cuts listed in Table~\ref{tab:cutflow-efficiency-m30}, for $m_S = 30.8$ and $62.4$ GeV, respectively. The mixing angle is chosen to be $\sin\theta = 0.1$. Bin widths are set to 2 GeV, while the y-axis represents the number of expected events per bin. We use luminosity $1~\rm ab^{-1}$ when evaluating the number of events.}
    \label{fig:mbb-after-cut}
\end{figure*}

One additional way to distinguish between signal and the $\mu e \bar{b}b$ background can be the correlation between missing transverse energy (MET) and the $p_T^{bb}$, as shown in Fig.~\ref{fig:pTbb-MET}, and the jet multiplicity.
For $W$-boson VBF, neutrinos can recoil off the $\bar{b}b$ system, contributing both high $p_T^{bb}$ and MET.
For the $\mu e \bar{b}b$ background, large $p_T^{bb}$ comes from recoiling off the electron and muon, which in principle could be detected and thus MET should be small.
Naively, one may expect that high $p_T^{bb}$ in $\mu e \bar{b}b$ events always corresponds to high-$p_T$ leptons and can be easily rejected by vetoing charged leptons.
However, we found that 13\% of such background events have no identified isolated electron or muon.
Among the $\mu e b\bar b$ events that satisfy
$p_T^{bb}>30~\mathrm{GeV}$ and survive the charged-lepton veto,
the four combinations of MET and $N_{\rm jet}$ have the following interpretations:
\begin{itemize}
    \item \textit{Low MET and $N_{\mathrm{jet}}=2$} ($6.43\%$).
    This region is dominated by events in which the hard $b\bar b$ system has moderate transverse recoil, but the reconstructed $p_T^{bb}$ is enhanced by showering, overlapped leptons, and jet reconstruction.
    The associated detector-level momentum imbalance produces moderate MET that remains below $50~\mathrm{GeV}$.
    A smaller contribution comes from genuine recoil against a missed forward muon or from a hard electron overlapping with one of the selected tagged jets.

    \item \textit{High MET and $N_{\mathrm{jet}}=2$} ($0.77\%$).
    This region is dominated by events in which the $b\bar b$ system recoils against a hard forward muon that fails tracking or reconstruction.
    The electron is generally soft and backward, while the missed muon supplies most of the reconstructed MET.
    A small remaining contribution arises from neutrinos in heavy-flavor decays or from detector-level momentum imbalance.

    \item \textit{Low MET and $N_{\mathrm{jet}}>2$} ($92.09\%$).
    This is the dominant region.
    One outgoing charged lepton generally supplies most of the hard recoil but fails the final electron or muon identification.
    Its energy nevertheless remains visible and is clustered into an additional jet.

    \item \textit{High MET and $N_{\mathrm{jet}}>2$} ($0.71\%$).
    In this small region, the source of MET and the object producing the additional jet are generally different.
    The MET can arise from neutrinos in semileptonic heavy-flavor decays or from a missed hard forward muon, while the additional jet originates from a visible but unidentified charged lepton or from extra heavy-flavor activity.
    Detector-level $b$-jet energy imbalance provides a smaller contribution.
\end{itemize}

\section{Analysis and results}
\label{sec:analysis}

We have discussed the kinematic variables in the previous section.
Based on that discussion, we define two event categories.
The first one, which we call the \emph{resolved} category, reconstructs the two $b$ quarks from the scalar decay as two separate jets.
The second one, the \emph{fat-jet} category, targets light scalars whose decay products are too soft or too collimated to be reconstructed as two jets, and instead looks for a single large-radius jet containing both $b$ hadrons.

\subsection{Resolved category}

The resolved category uses the following event selection criteria:
\begin{itemize}
    \item At least two $b$-tagged jets.
    \item $p_T^{bb} > 30$ GeV.
    \item Veto any observed, isolated charged lepton.
    \item $\slashed{E}_T > 50$ GeV.
    \item Jet multiplicity equals to 2.
\end{itemize}
After selecting the events, we fill the events into bins of $m_{bb}$ from 4 GeV up to 120 GeV with 2 GeV bin widths.

Table~\ref{tab:cutflow-efficiency-m30} shows how our analysis cuts work for the background events and the signal sample with $m_S = 30.8$ GeV.
Most of the $\mu e \bar{b}b$ background is removed by the combination of cuts.
On the other hand, all these cuts combined can only reduce the background from $W$ boson fusion by an $O(1)$ factor, leaving them to be distinguished by the invariant mass window of $\bar{b}b$.

Fig.~\ref{fig:mbb-after-cut} shows the total number of events distributed in $m_{bb}$, with bin-width set to be 2 GeV, after all the analysis cuts.
We assume that $\sin\theta = 0.1$ and the total integrated luminosity is $1~\rm ab^{-1}$.
In the left panel, the scalar mass is 30.8 GeV, and the number of selected signal events peaks around $m_{bb} \simeq 25~\rm GeV$.
The signal events in this mass range is comparable to the number of background events, leading to a high statistical significance.
In the right panel, the scalar mass is 62.4 GeV, and the number of signal events peaks around $m_{bb} \simeq 48~\rm GeV$.
While the number of signal events is smaller than the background events, the signal rate is about $10\%$ of the background rate.
Correspondingly, the resolved category alone can probe a mixing angle much smaller than 0.1 for $m_S = 30.8$ GeV, while $m_S = 62.4$ GeV is marginal for this mixing angle.

The resolved category loses its efficiency quickly for lighter scalars.
The scalar is produced with a transverse momentum of a few tens of GeV, so that the angular separation of the two $b$ quarks is roughly $\Delta R_{bb} \simeq 2 m_S/p_T^{S}$, and each $b$ quark carries a transverse momentum of order $p_T^S/2$.
For $m_S \lesssim 20$ GeV the two $b$ quarks are therefore merged into a single $R=0.4$ jet or fall below the jet $p_T$ threshold.
Even with a jet threshold of 15 GeV, the efficiency of the resolved selection drops from $10\%$ at $m_S = 30.8$ GeV to $2.3\%$ at $19.2$ GeV and $0.1\%$ at $12$ GeV. 

\subsection{Fat-jet category}

To recover the light scalars, we reconstruct in addition large-radius jets with the anti-$k_T$ algorithm with $R=1.0$ from the same calorimeter towers, and require $p_T^{J} > 30$ GeV and $|\eta_J|<4$.
A light scalar then appears as a single fat jet that contains two $b$ hadrons, and whose invariant mass $m_J$ reconstructs the scalar mass.
Such double-$b$ tagging of a single jet has been developed at the LHC for boosted $H\to b\bar b$ and for light resonances decaying to $b\bar b$~\cite{CMS:2017wtu,ATLAS:2020ahi}.

We do not attempt to simulate a double-$b$ tagging algorithm.
Instead, we emulate it with the generator-level information: a fat jet is a candidate if at least two weakly-decaying $b$ hadrons with $p_T>5$ GeV and $|\eta|<4$ lie within $\Delta R<1.0$ of the jet axis, and a candidate is tagged with probability $\epsilon_b^2$, where $\epsilon_b$ is the single $b$-tagging efficiency of the detector card ($\epsilon_b = 0.75$ for $|\eta_J|<2.5$ and $0.60$ for $2.5<|\eta_J|<4$).
The resulting double-$b$ efficiency is $56\%$ in the central region.  Double b-taggers with efficiency in this range have been demonstrated at the LHC \cite{CMS:2025kje}.
Fat jets with fewer than two $b$ hadrons are never tagged; we come back to this assumption below. 

The event selection of the fat-jet category is:
\begin{itemize}
    \item One double-$b$-tagged fat jet with $p_T^J > 30$ GeV. If there are several, the one with the highest $p_T$ is used.
    \item Veto any observed, isolated charged lepton.
    \item $\slashed{E}_T > 50$ GeV.
    \item No $R=0.4$ jet outside the fat jet, i.e.\ with $\Delta R > 1.0$ from its axis.
\end{itemize}
The last three criteria are the same as in the resolved category, with the jet multiplicity requirement replaced by a veto on additional jets.
The selected events are filled into bins of the fat-jet mass $m_J$, without grooming, from 4 GeV up to 120 GeV with 2 GeV bin widths.
For this category the background samples are generated without the $\Delta R_{bb}>0.4$ pre-selection of Eq.~\eqref{eq:precut}, since the region of small $\Delta R_{bb}$ is precisely the one selected here.

\begin{table*}[th]
    \centering
    \begin{tabular*}{\textwidth}{@{\extracolsep{\fill}}ccccc@{}}
        \toprule
        \multirow{2}{5cm}[-1ex]{\centering Cumulative selection}
        & \multicolumn{4}{c}{Selection efficiency} \\
        \cmidrule(lr){2-5}
        & Signal ($12$ GeV)
        & Signal ($30.8$ GeV)
        & $\nu\nu b\bar b$
        & $\mu e b\bar b$ \\
        \midrule
        Fat jet with two $b$ hadrons
        & $66.8\%$ & $47.4\%$ & $1.31\%$ & $1.01\%$ \\
        \midrule
        Double-$b$ tag
        & $35.0\%$ & $25.0\%$ & $0.69\%$ & $0.49\%$ \\
        \midrule
        Charged-lepton veto
        & $34.8\%$ & $24.6\%$ & $0.68\%$ & $0.061\%$ \\
        \midrule
        $\not\!\!E_T>50~\mathrm{GeV}$
        & $23.6\%$ & $21.3\%$ & $0.47\%$ & $0.0016\%$ \\
        \midrule
        No additional jet
        & $23.6\%$ & $21.2\%$ & $0.25\%$ & $0.0012\%$ \\
        \bottomrule
    \end{tabular*}
    \caption{Cumulative cut-flow efficiencies of the fat-jet category for the signal with $m_S=12$ and $30.8~\mathrm{GeV}$ and for the background events.
    The minimum $p_T$ of the $R=0.4$ jets used in the additional-jet veto is 15 GeV.}
    \label{tab:cutflow-fatjet}
\end{table*}

Table~\ref{tab:cutflow-fatjet} shows the cut flow of the fat-jet category.
For $m_S = 12$ GeV, $24\%$ of the signal events are selected, to be compared with $0.1\%$ in the resolved category.
The efficiency is almost independent of the scalar mass up to $m_S\simeq 30$ GeV.
The $\nu\nu b\bar b$ background is suppressed to $0.25\%$, because the $b\bar b$ pair in this background mostly comes from the $Z$ and the Higgs bosons and is not contained in a single jet;
the part that survives is the low-mass continuum from an off-shell photon.
As in the resolved category, the $\mu e b\bar b$ background is removed by the lepton veto and the $\slashed{E}_T$ cut.

\begin{figure*}[t!]
    \centering
    \includegraphics[width=0.48\linewidth]{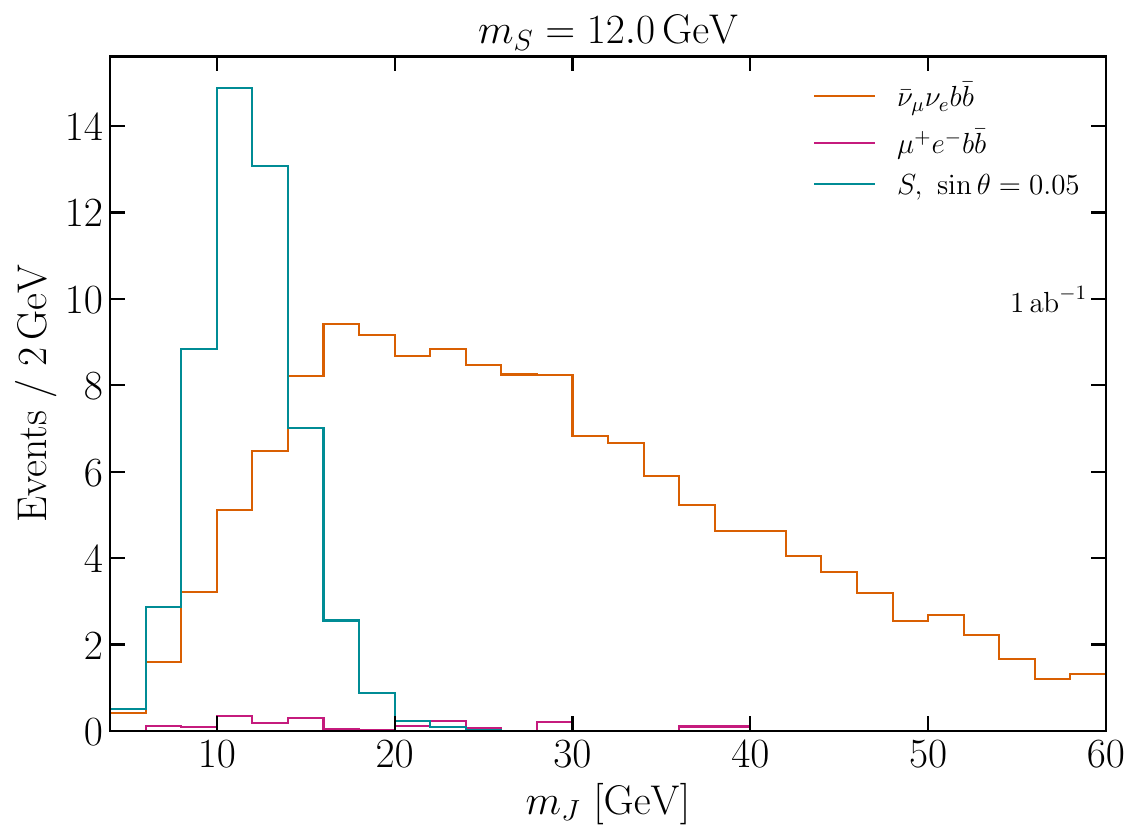}
    \includegraphics[width=0.48\linewidth]{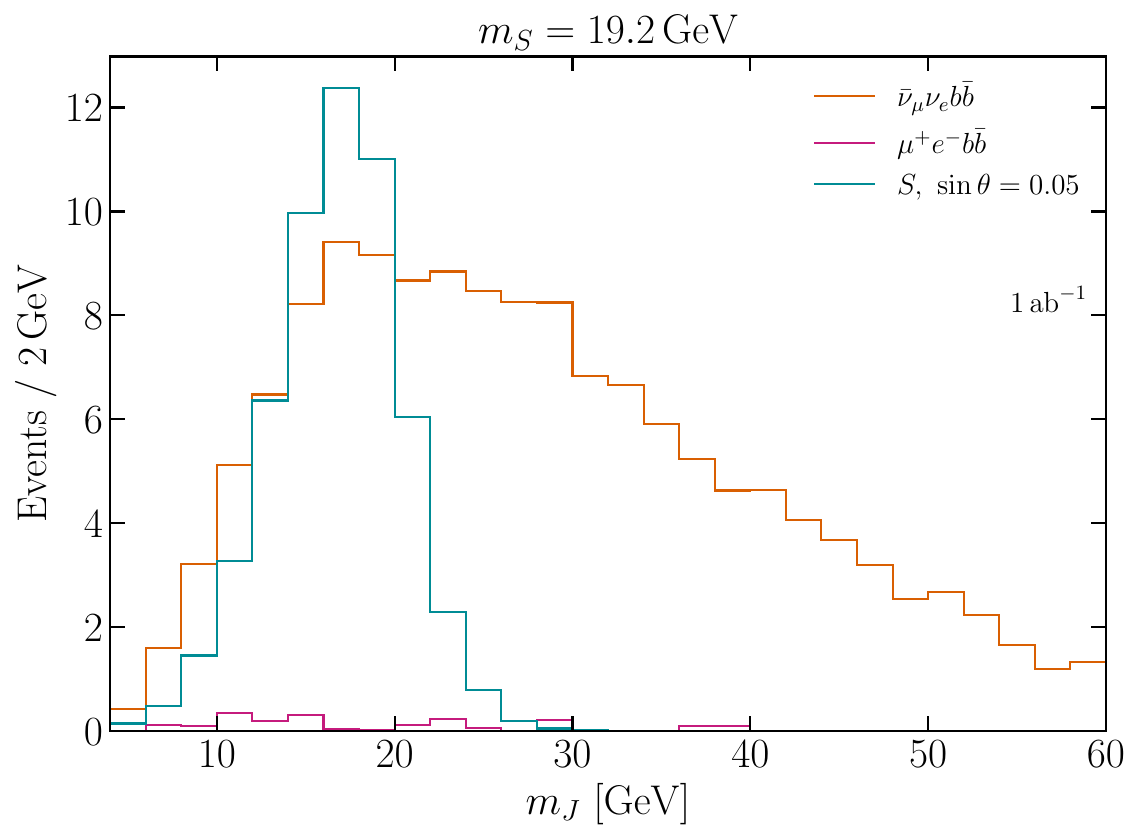}
    \caption{Fat-jet mass distribution in the fat-jet category after all the selection cuts listed in Table~\ref{tab:cutflow-fatjet}, for $m_S = 12$ and $19.2$ GeV, respectively. The mixing angle is chosen to be $\sin\theta = 0.05$. Bin widths are set to 2 GeV, while the y-axis represents the number of expected events per bin. We use luminosity $1~\rm ab^{-1}$ when evaluating the number of events.}
    \label{fig:mfat-after-cut}
\end{figure*}

Fig.~\ref{fig:mfat-after-cut} shows the fat-jet mass distribution after all the cuts for $m_S = 12$ and $19.2$ GeV, with $\sin\theta = 0.05$ and $1~\rm ab^{-1}$.
The signal forms a peak close to $m_S$ with a width of a few GeV, on top of a background of only a few events per bin.
The signal already exceeds the background at a mixing angle as small as $\sin\theta = 0.05$.

\subsection{Combination and sensitivity}

The two categories are made exclusive by giving priority to the fat-jet category:
an event with a double-$b$-tagged fat jet is assigned to the fat-jet category, and all the other events are passed to the resolved selection.
We give the priority to the fat jet because it has the better mass resolution and the smaller background for the events that satisfy both selections.
The $m_J$ histogram of the fat-jet category and the $m_{bb}$ histogram of the resolved category are then used together.

\begin{figure*}[t!]
    \centering
    \includegraphics[width=0.9\linewidth]{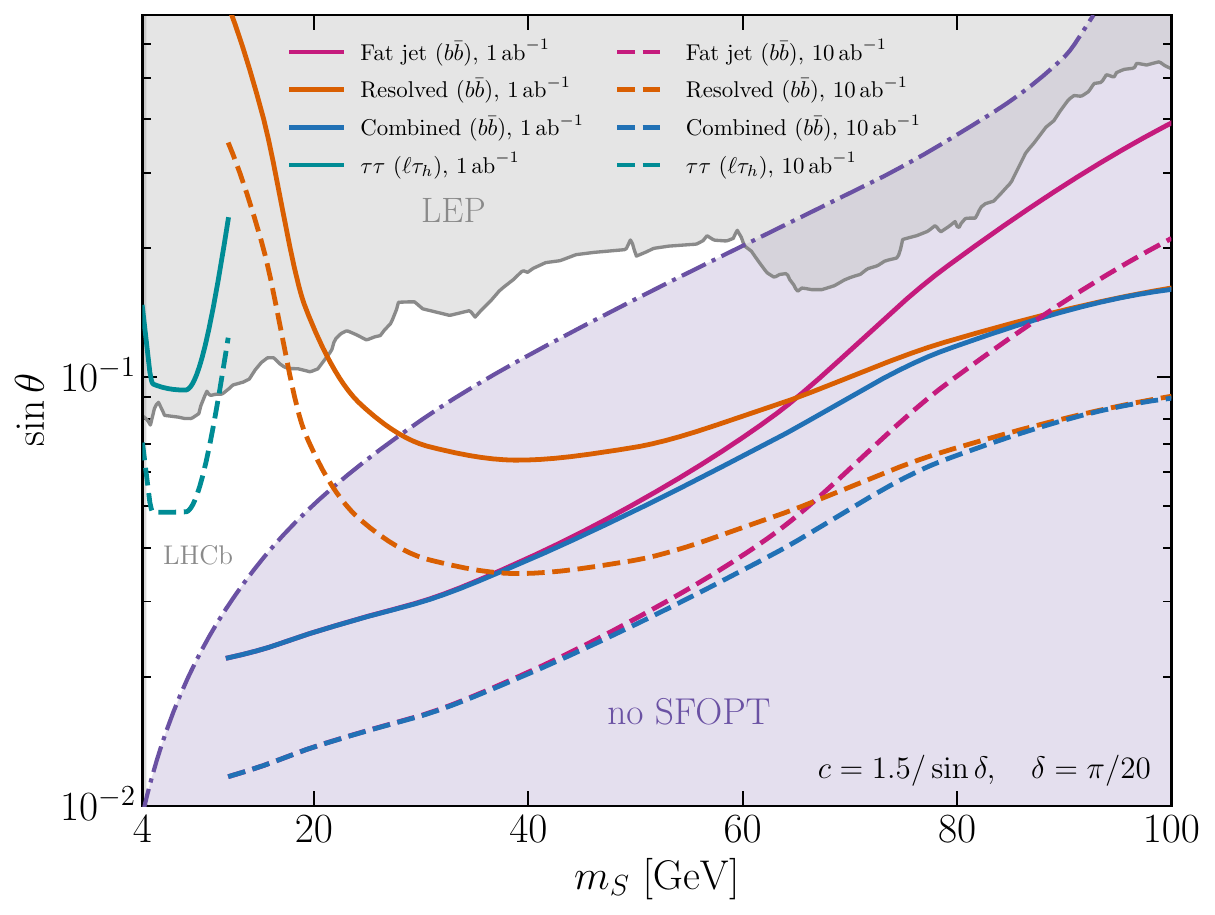}
    \caption{Result of sensitivity reach, combining the fat-jet and the resolved categories. Different colors show results under different minimum jet $p_T$ thresholds for a successful reconstruction of the $R=0.4$ jets. Solid lines: projected sensitivities for luminosity $1~\rm ab^{-1}$. Dashed lines: projected sensitivities for luminosity $10~\rm ab^{-1}$. Dashed lines: the resolved category alone for $1~\rm ab^{-1}$. Gray: excluded by LEP search combined from Ref.~\cite{L3:1996ome,OPAL:2002ifx,LEPWorkingGroupforHiggsbosonsearches:2003ing}. Pink line and shaded region: boundary of the strong first-order phase transition in the ALP-Higgs model with $c=1.5/\sin\delta$ and $\delta = \pi/20$, as revisited under \texttt{LeWRON}~\cite{Wang:2026jjn}; no strong first-order phase transition is triggered in the shaded region (see Sec.~\ref{sec:ewpt}).}
    \label{fig:reach}
\end{figure*}

Fig.~\ref{fig:reach} shows the resulting expected sensitivity curve under different jet $p_T$ thresholds.
We approximate the log-likelihood ratio, under a background-only hypothesis, as
\begin{align}
    \Delta \chi^2(\theta) = \sum_i\frac{S_i(\theta)^2}{S_i(\theta)+B_i}\,,
\end{align}
where $S_i$ ($B_i$) are the number of signal (background) events in the $i$-th bin, and the sum runs over the bins of both categories.
We use $\chi^2 = 2.71$ to obtain the expected sensitivity (one-sided) limit at 95\% confidence level.
We show the result for two different integrated luminosities: $\mathcal{L}=1~\rm ab^{-1}$ and $\mathcal{L}=10~\rm ab^{-1}$.  The resulting bounds on the mixing angle scale approximately as $\mathcal{L}^{-1/4}$.

The orange lines show the sensitivity of the resolved category alone.
It degrades rapidly below $m_S \simeq 25$ GeV, and depends strongly on the jet $p_T$ threshold there, because the two $b$ quarks are too collinear or too soft to be reconstructed as two separate jets.
The fat-jet category removes this loss.
For $m_S = 12$ GeV, the sensitivity with $1~\rm ab^{-1}$ improves from $\sin\theta = 0.74$ to $\sin\theta = 0.022$, and it reaches $0.012$ with $10~\rm ab^{-1}$.
The combined sensitivity is better than that of the resolved category alone for all $m_S \lesssim 60$ GeV, and it is almost independent of the jet $p_T$ threshold, since the fat-jet category uses the $R=0.4$ jets only in the veto on additional jets.
When the scalar is heavier, the two $b$-jets are well separated and the fat-jet category does not contribute; there the resonance peak is closer to the one from the backgrounds, and the sensitivity gets weaker.
Overall, the sensitivity is the best at the lowest mass considered, $\sin\theta \simeq 0.02$ for $m_S = 12$ GeV, and stays below $0.05$ up to $m_S \simeq 50$ GeV with $1~\rm ab^{-1}$.

A few remarks on the assumptions of the fat-jet category are in order.
First, the results shown include only the backgrounds with a genuine $b\bar b$ pair, while final states such as $\nu\nu c\bar c$ and $\nu\nu q\bar q$ can fake a double-$b$-tagged fat jet.
We have generated the $\nu\nu c\bar c$, $\nu\nu q\bar q$ ($q=u,d,s$) and $\mu e c\bar c$ backgrounds, and found that, for example at $m_S=12$ GeV, the sensitivity changes from $0.022$ to $0.03$ when conservative mis-tag rates of $0.3^2$ for charm and $0.1^2$ for light flavors are included \cite{CMS:2025kje}.
Second, the double-$b$ tagging efficiency is an assumption rather than the output of a tagging algorithm, and we assume that $b$ hadrons can be identified down to $p_T = 5$ GeV.
The results depend only weakly on this threshold, since the requirement $p_T^J > 30$ GeV makes both $b$ hadrons typically much harder; raising it to 10 GeV changes the sensitivity by a few percent at most.
Third, the ungroomed jet mass is used as it is; this relies on the clean environment of a lepton collider, without pile-up, and beam-induced backgrounds are not included in our simulation.
A dedicated study of the heavy-flavor tagging performance of the $\mu$TRISTAN detector is necessary to quantify these effects.

Finally, we comment on scalars lighter than the mass range studied here.
Below the $b\bar b$ threshold the scalar decays into $c\bar c$, $\tau^+\tau^-$ and gluons, with a branching ratio to $\mu^+\mu^-$ of only $2\times10^{-3}$, and the search becomes considerably harder.
We have made a first estimate for $4~\mathrm{GeV}<m_S<12~\mathrm{GeV}$ with the same production process.
The $\mu^+\mu^-$ channel gives a narrow peak, but it suffers from the small branching ratio and from the $\nu\nu\mu^+\mu^-$ continuum, and reaches only $\sin\theta\simeq0.35$ ($0.18$) with $1~\rm ab^{-1}$ ($10~\rm ab^{-1}$).
In the $\tau^+\tau^-$ channel the two $\tau$ leptons are merged into a single narrow jet, the neutrinos prevent the reconstruction of a mass peak, and jets faking such a $\tau$ pair are expected to be an important background.
Even when we neglect the fake background and assume an identification efficiency of $50\%$ for a collimated pair of a lepton and a hadronically decaying $\tau$, the sensitivity is $\sin\theta\simeq0.1$ with $1~\rm ab^{-1}$, comparable to the LEP bound.
This is also shown in the green curves of Fig.~\ref{fig:reach}.

\subsection{Electroweak phase transition from Higgs-mixing scalar}
\label{sec:ewpt}

The Higgs-mixing scalar modifies the scalar potential, thus might render the EWPT first order.
In this subsection, we revisit the ALP-Higgs model~\cite{Jeong:2018jqe,Jeong:2018ucz,Harigaya:2023bmp} as an illustrative example to show that $\mu$TRISTAN can probe the parameter space that triggers a strong first-order phase transition.

The ALP-Higgs model extends the SM scalar sector with a singlet scalar whose potential is axion-like,
\begin{align}
    V_0 =& -(\mu_H^2 - A f \cos \delta) |H|^2 + \lambda|H|^4 \nonumber \\
    &+ \mu_S^2 f^2 \left(1 - \cos \left(\frac{S}{f}\right)\right) \nonumber \\
    &- A f (|H|^2 - v^2) \cos\left(\frac{S}{f} - \delta\right)\,,
\end{align}
where $v \simeq 174~\rm GeV$ is the measured vacuum expectation value (vev) of the Higgs.
While the global vev is $(h=\sqrt{2} v, S=0)$ at $T=0$, another local vev exist at $h=0$ with non-zero $S$.
In the large $f$ limit, this non-zero vev is approximately
\begin{align}
    \langle S \rangle (h=0) \simeq - \frac{A}{\mu_S^2}v^2 \sin\delta\,.
\end{align}
We thus parametrize $f$ in terms of this $S$ vev as
\begin{align}
    f \equiv c \langle S \rangle = c \frac{A}{\mu_S^2}v^2 \sin\delta\,.
\end{align}
A dedicated study under one-loop calculation of the thermal potential has shown that this model is able to render EWPT strong first-order for both MeV and GeV scale ALPs~\cite{Harigaya:2023bmp}.

We improve the computation of this model with the help of \texttt{LeWRON}, an agentic framework for EWPT analysis~\cite{Wang:2026jjn}.
We refer readers to the appendix of Ref.~\cite{Wang:2026jjn} for details of revised loop corrections and counterterms.
We numerically solve the tunneling profile for bubble nucleation and identify the parameter space corresponding to $v_n/T_n > 1$ with part of the coding functions from \texttt{CosmoTransitions}~\cite{Wainwright:2011kj}. Here, $T_n$ is the nucleation temperature where the bubble nucleation rate per Hubble volume and per Hubble time is one.
$v_n$ is the Higgs vev at $T_n$.

The pink line in Fig.~\ref{fig:reach} shows the boundary $v_n/T_n = 1$ in the ALP-Higgs model with $\delta = \pi/20$ and $c = 1.5/\sin\delta$.
In the pink shaded region below the line, SFOPT is not achieved.
One can see that the sensitivity curves lie below the boundary for all the masses considered, $m_S \geq 12$ GeV, already with $1~\rm ab^{-1}$:
the whole parameter space of this model with a strong first-order phase transition can be probed by $\mu$TRISTAN.
Without the fat-jet category, the region below $30$ GeV would be left uncovered.

\section{Conclusion and Discussion}
\label{sec:conclusion}

Higgs-mixing singlet scalar is a well-motivated extension to the Standard Model in various scenarios.
Though extensively searched in the literature, the 30-year-old LEP constraint is still the most stringent constraint for the scalar with a mass of a few tens of GeV~\cite{L3:1996ome}.
In this work, we investigate the future sensitivity of the proposed $\mu$TRISTAN collider, showing great sensitivity to such a scalar with a mass between 12 GeV and 100 GeV.

We use the proposed $\mu$TRISTAN collider with a 1 TeV $\mu^+$ beam and a $30$ GeV $e^-$ beam.
The singlet scalar can be produced via both $W$ boson fusion and $Z$ boson fusion, with the former dominating the production process.
Such a scalar dominantly decays into a pair of $b$ quarks, which then shower and are reconstructed as b-jets.
The background events come from two categories: a $W$ boson fusion process creating a pair of $b$ quarks, converting the initial beam into neutrinos, known as the $\nu \nu \bar{b}b$ background, and neutral current fusion/radiation processes creating the $b$ quark pair while keeping the original beam particles, known as the $\mu e \bar{b}b$ background.

In this setup, most of the event particles follow the muon beam direction.
Assuming an HL-LHC-like forward detector, most of the $b$ quarks can enter the geometric acceptance.  
While the $\mu e \bar{b}b$ background can be significantly vetoed by various cuts, including minimum cuts of $p_T^{bb}$, $\slashed{E}_T$, vetoing charged leptons, and requiring jet multiplicity, the $\nu \nu \bar{b}b$ background behaves quite similarly to the signal events and can only be distinguished by the distribution of the invariant mass of the $\bar{b}b$ system.
We consider two search strategies.  For heavier singlets we  require two $b$-jets and use the distribution of $m_{bb}$ to help separate signal from background.  At lighter mass it is more efficient to look for a single fat jet, containing two $b$-tags, whose invariant mass is close to the singlet mass.

We show that the $\mu$TRISTAN collider with an integrated luminosity of 1 $\rm ab^{-1}$ can improve the current existing limits by a factor of 4--5, while the $10~\rm ab^{-1}$ sensitivity can improve by almost one order of magnitude.
The projection can probe models that render a strong first-order electroweak phase transition.
We use the ALP-Higgs model as an illustrative example, showing that $\mu$TRISTAN can cover most of the parameter space that can trigger the first-order phase transition, with the only remaining viable region for scalar masses below about $12$ GeV.

\section*{Acknowledgements}

We would like to thank Koji Nakamura for useful comments
on the $p_T$ threshold in future collider experiments.
This work is supported in part by the JSPS KAKENHI Grant Numbers 22K21350 (R.K.) and the U.S.-Japan Science and Technology Cooperation Program in High Energy Physics 2025-20-2 (R.K.).
I.R.W.~and P.J.F.~are supported by Fermi Forward Discovery Group, LLC under Contract No. 89243024CSC000002 with the U.S. Department of Energy, Office of Science, Office of High Energy Physics.
I.R.W.\, is also supported by the DOE distinguished scientist fellowship grant FNAL 22-33.

\bibliography{main}
\end{document}